\documentclass[conference]{IEEEtran}
\IEEEoverridecommandlockouts

\usepackage{cite}
\usepackage{amsmath,amssymb,amsfonts}
\usepackage{algorithm}
\usepackage{algorithmic}
\usepackage{graphicx}
\usepackage{textcomp}
\usepackage{wrapfig}
\usepackage{xcolor}
\def\BibTeX{{\rm B\kern-.05em{\sc i\kern-.025em b}\kern-.08em
    T\kern-.1667em\lower.7ex\hbox{E}\kern-.125emX}}
\usepackage[letterpaper, top=0.75in, bottom=1.04in, left=0.75in, right=0.75in]{geometry}
\begin{document}

\title{NOMA-Assisted Adaptive Semantic Communication for Multimodal UAV Edge Computing in Low-Altitude 3D Urban Networks}

\author{\IEEEauthorblockN{Anamika Mangore}
\IEEEauthorblockA{Computer Science and Engineering \\
Indian Institute of Technology Indore\\
Indore, Madhya Pradesh, India \\
phd2501101001@iiti.ac.in}
\and
\IEEEauthorblockN{Bodhisattwa Baidya}
\IEEEauthorblockA{Computer Science and Electronics \\
Ramakrishna Mission Vidyamandira\\
Belur Math, West Bengal, India \\
bodhisattwabaidya@ieee.org}
\and
\IEEEauthorblockN{Ayan Mondal}
\IEEEauthorblockA{Computer Science and Engineering \\
Indian Institute of Technology Indore\\
Indore, Madhya Pradesh, India \\
ayanm@iiti.ac.in}
}
\maketitle

\begin{abstract}
UAV-enabled semantic communication~(SemCom) systems allow one device to offload per time slot and keep the semantic symbol count fixed, which wastes spectral resources
and leaves compression gains on the table. This paper addresses both limitations by proposing a Non-Orthogonal Multiple Access (NOMA) assisted adaptive SemCom framework for multi-modal UAV mobile edge computing~(MEC) in low-altitude 3D urban environments. We jointly optimize NOMA power allocation, adaptive semantic symbol counts, UAV 3D trajectory, task offloading indicators, and computing 
resources through the proposed Adaptive NOMA-based Alternating and soft-Penalty Proximal Policy Optimization (ANA-P3O) algorithm, which combines an exact penalty-based discrete optimizer with soft penalty-based proximal policy optimization (PPO). 
Simulation results show that ANA-P3O achieves a reward gain of $25.86$ and a $2.1\%$ task delay reduction over the PA-P3O baseline. The agent also discovers on its own that symbol counts
should rise as the UAV nears devices and drop when
distant, tying compression directly to trajectory, something a fixed-codec system fundamentally
cannot do.
\end{abstract}

\begin{IEEEkeywords}
UAV, Mobile Edge Computing, Mixed-Integer Nonlinear Program, Semantic Communication.
\end{IEEEkeywords}

\section{Introduction}
\label{sec:intro}
\IEEEPARstart{S}mart city applications such as self-driving cars, augmented reality, and real-time video analytics have created unprecedented demand for low-latency, computationally intensive services at the edge~\cite{Dong2024TaskOffloading}. Ground devices,
constrained by limited onboard computational resources,
increasingly rely on mobile edge computing~(MEC) to
offload delay-sensitive tasks to the nearby edge
servers~\cite{Behera2023FuzzyOffloading}. Various MEC systems have been proposed recently, but the use of UAVs is very promising because of flexibility in deployment, line-of-sight (LoS) channels, and dynamic relocation of aerial servers when traffic is not uniformly distributed~\cite{Deng2024UAVMEC}.

Semantic communication~(SemCom) has fundamentally
transformed the task offloading efficiency by transmitting task-related semantic features rather than raw data bits, resulting in a significant reduction in the amount of bandwidth used while maintaining task fidelity~\cite{Zhang2025SemanticEdge}. There have been numerous studies combining SemCom with the UAV-MEC architecture~\cite{Hoa2025JointEdgeSemCom}, but two major drawbacks common to all these works remain. The first limitation concerns single-channel access, in which only one ground device can perform offloading per time slot. This results in sub-optimal utilization of spectral bandwidth in case
multiple devices are involved in the process. The second
drawback involves treating $\Phi_k$, the number of semantic
symbols, as a static parameter, precluding the compression and latency gains achievable through dynamic adaptation to channel quality and UAV positioning. These limitations are compounded by the
predominant simplification of UAV mobility to two-dimensional trajectories, which ignores the coupling
between altitude, LoS probability, and propulsion
energy~\cite{Xu2025SemanticUAV}.

This paper addresses these gaps through a NOMA-assisted adaptive SemCom framework for multi-modal task offloading in low-altitude 3D urban
MEC networks: a UAV flies a 3D trajectory while serving multiple devices simultaneously via power-domain NOMA with successive interference
cancellation (SIC). A neural surrogate, trained offline on DeepSC-VQA data, models semantic accuracy as a differentiable function of symbol count and channel quality, letting $\Phi_k$ become a continuous variable
optimized jointly with trajectory and resource allocation. The resulting mixed-integer nonlinear program is solved using the proposed ANA-P3O algorithm, \textit{Adaptive NOMA-based Alternative and soft-penalty Proximal Policy Optimization (ANA-P3O)}.

\begin{table*}[t]
\centering
\caption{Comparison with representative related works
         on UAV-MEC and semantic communication systems.}
\label{tab:related}
\footnotesize
\renewcommand{\arraystretch}{1.25}
\setlength{\tabcolsep}{6pt}
\begin{tabular}{|p{0.8cm}|p{1.8cm}|p{6.2cm}|p{6.2cm}|}
\hline
\textbf{Ref.} &
\textbf{Method} &
\textbf{Key Contributions} &
\textbf{Limitations} \\
\hline

\cite{Zhang2025SemanticEdge}
& Survey
& Tutorial on task-oriented SemCom covering
  knowledge graphs and cross-layer
  resource management
& Survey only; no system design;
  no UAV-MEC or NOMA \\
\hline

\cite{Xu2025SemanticUAV}
& PA-P3O:\newline EP $+$ PPO
& Jointly optimizes 3D UAV trajectory, offloading
  indicators, and computing resources for
  multi-modal SemCom-MEC; shows the
  elevation-angle-distance tradeoff
& One device per slot; fixed $\Phi_k$;
  no NOMA; no adaptive compression \\
\hline

\cite{mu2023}
& Semi-NOMA\newline SemCom
& Heterogeneous semantic and bit transmission
  via semi-NOMA; joint beamforming and
  semantic encoding for ground networks
& Ground-based only; no UAV or 3D trajectory;
  single-modal; fixed symbol count \\
\hline

\cite{zheng2025}
& DRL scheduling
& QoE-driven bandwidth and compute allocation
  for UAV-assisted SemCom-MEC under
  semantic reliability constraints
& Single-modal only; fixed codec;
  no 3D altitude; no NOMA \\
\hline

\textbf{This work}
& \textbf{ANA-P3O:}\newline
  \textbf{EP $+$ SP-PPO}
& \textbf{NOMA multi-device simultaneous offloading;}
  \textbf{adaptive symbol count}~$\boldsymbol{\Phi_k[t_n]}$\textbf{;}
  \textbf{neural surrogate}
  ($R^2\!=\!0.9995$)\textbf{;}
  \textbf{3D trajectory optimisation;}
  \textbf{codec-position coupling discovery}
& Simulation-based validation;
  single UAV;
  $K\!=\!5$ ground devices \\
\hline

\end{tabular}
\end{table*}

The principal contributions of this paper are as
follows:

\begin{enumerate}

    \item \textbf{NOMA-Assisted Multi-Device Offloading Framework:}
    We introduce a power-domain NOMA offloading framework for UAV-enabled SemCom-MEC networks, wherein multiple ground devices transmit
    simultaneously within each slot under SIC decoding, departing from the single-device-per-slot model used throughout prior UAV-SemCom-MEC work. Power is allocated in closed form, inversely with channel gain, so every active device meets its semantic accuracy constraint within the shared NOMA power budget.

    \item \textbf{Adaptive Semantic Compression
    via Neural Surrogate Modeling:}
    We introduce the semantic symbol count~$\Phi_k[t_n]$, which is treated as a time-varying joint optimization variable rather than the fixed codec
    parameter assumed across existing SemCom-MEC literature. A compact neural surrogate ($R^2\!=\!0.9995$, $\mathrm{RMSE}\!=\!0.0052$) trained on DeepSC-VQA data enables differentiable estimates of accuracy at every PPO step, making this adaptation tractable within a reinforcement learning framework.

    \item \textbf{ANA-P3O Alogorithm:}
    We develop ANA-P3O, which decomposes the intractable MINLP into an exact penalty~(EP)-based alternating optimizer, which resolves discrete offloading indicators and NOMA power allocation in closed form, and a soft-penalty (SP) PPO agent acting over a 23-dimensional continuous space spanning 3D trajectory, per-device computing resources, adaptive semantic symbol counts, substantially extending the 8-dimensional action space of the PA-P3O baseline.

    \item \textbf{ Codec-Position Coupling Effect:}
    We discover the trained agent learns to raise semantic symbol counts as the UAV nears ground devices and compresses more aggressively at
    distance, evidence that trajectory and compression jointly optimize, a behavior no fixed-codec system can exhibit.

\end{enumerate}

The remainder of this paper is organized as follows.
Table~\ref{tab:related} reviews related work.
Section~\ref{sec:system} presents the system model.
Section~\ref{sec:problem} formulates the problem formulation. 
Section~\ref{sec:algorithm} details the proposed
ANA-P3O algorithm 
 and simulation results, 
Section~\ref{sec:conclusion} concludes the paper and future work.


\section{System Model}
\label{sec:system}
\begin{figure}[h]
    \centering
    \includegraphics[width=1.0\linewidth]{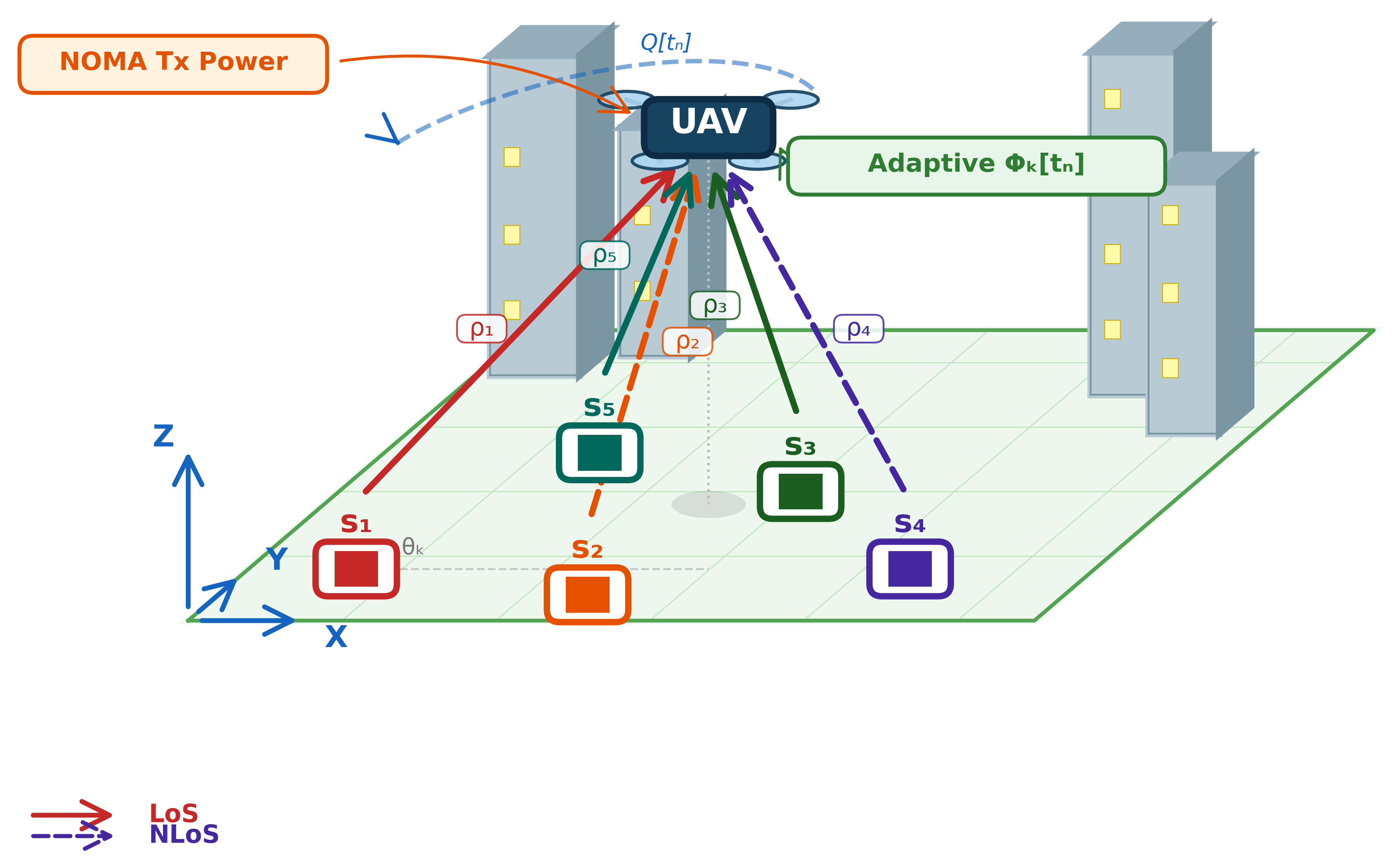}
    \caption{System model: rotary-wing UAV serves $K\!=\!5$ devices
via NOMA (solid: LoS, dashed: NLoS), with $\boldsymbol{\Phi}_k[t_n]$
and $\mathbf{Q}[t_n]$ jointly optimised.}
    \label{fig:system _model}
\end{figure}

As shown in Fig.~\ref{fig:system _model}, we consider a low-altitude urban MEC network in which a rotary-wing UAV acts as a mobile aerial edge server for $K$ ground devices, $\mathcal{K} = \{1,\ldots,K\}$, each producing heterogeneous multi-modal tasks (text and image). Device
$s_k$ sits at a fixed horizontal location $\mathbf{w}_k \in \mathbb{R}^{2\times 1}$, and the service horizon $T$ is divided into $N$ equal slots of duration $\Delta t$, $\mathcal{N} = \{1,\ldots,N\}$.

At slot $t_n$, the UAV occupies position $\mathbf{Q}[t_n]
= [\mathbf{q}^\top[t_n], z[t_n]]^\top \in
\mathbb{R}^{3\times 1}$, where $\mathbf{q}[t_n]$ is the
horizontal coordinate and $z[t_n] \in [Z_{\min},
Z_{\max}]$ the altitude. Its distance to device $s_k$ is
\begin{equation}
    d_k[t_n] = \sqrt{z^2[t_n] +
    \|\mathbf{q}[t_n]-\mathbf{w}_k\|^2}.
    \label{eq:distance}
\end{equation}
Consecutive-slot displacements obey $\|\mathbf{q}[t_{n+1}]
- \mathbf{q}[t_n]\| \leq V_{xy}^{\max}\Delta t$ and
$|z[t_{n+1}]-z[t_n]| \leq V_z^{\max}\Delta t$, with the
return constraint $\|\mathbf{Q}[t_N]-\mathbf{Q}[t_1]\|
\leq q^{\max}$ enforcing periodic coverage


\subsection{NOMA Air-Ground Channel Model}
\label{subsec:channel}

In urban environments, the air-ground channel follows the probabilistic LoS model~\cite{AlHourani2014AirGroundPathLoss}.
The LoS probability for device $s_k$ is a
sigmoid function of the elevation angle
$\theta_k[t_n] = \frac{180}{\pi}
\arctan\!\left(\frac{z[t_n]}
{\|\mathbf{q}[t_n] -
\mathbf{w}_k\|}\right)$, expressed as \textemdash~
    $P_k^L[t_n] = B_c +
    ({B_d}/[{1 +
    e^{-(B_a + B_b\,\theta_k[t_n])]}}])$, where $B_a$, $B_b$, $B_c$, $B_d$ are
environment-dependent urban parameters.
The expected channel power gain is
\begin{equation}
    \beta_k[t_n] =
    P_k^L[t_n]\,\beta_0
    d_k^{-\alpha_L}[t_n] +
    \left(1-P_k^L[t_n]\right)
    \mu\beta_0
    d_k^{-\alpha_N}[t_n],
    \label{eq:channel}
\end{equation}
where $\beta_0$ is the reference channel
gain at $1$\,m, $\mu < 1$ is the additional
NLoS attenuation factor; and $\alpha_L$ and $\alpha_N$ denote the LoS and NLoS path loss exponents, respectively.

To overcome the single-device-per-slot
spectral bottleneck of prior
works~\cite{Xu2025SemanticUAV}, we introduce
power-domain NOMA, enabling all $K$ devices
to transmit concurrently within each time
slot. Under successive interference
cancellation~(SIC) decoded in descending
order of channel gain, the received
signal-to-interference-plus-noise
ratio~(SINR) for device $s_k$ is
\begin{equation}
    \gamma_k[t_n] =
    \frac{\rho_k[t_n]\,\beta_k[t_n]}
    {\displaystyle
    \sum_{j\,:\,\beta_j[t_n]
    < \beta_k[t_n]}
    \rho_j[t_n]\,\beta_j[t_n]
    + \sigma^2},
    \label{eq:sinr}
\end{equation}
where $\rho_k[t_n]$ is the NOMA transmit
power of device $s_k$ subject to
$\sum_{k=1}^{K}\rho_k[t_n]
\leq P^{\max}$, $\forall\,n$, and
$\sigma^2$ is the noise power.

\subsection{Adaptive Semantic Communication and Task Model}
\label{subsec:semcom}

Each device $s_k$ encodes its task $d_k^{\mathrm{tex}}$
sentences and $d_k^{\mathrm{ima}}$ images, requiring
$l_k^{\mathrm{tex}}$ and $l_k^{\mathrm{ima}}$ cycles
per unit into $\Phi_k^{\mathrm{tex}}[t_n]$ text and
$\Phi_k^{\mathrm{ima}}[t_n]$ image semantic symbols via
DeepSC-VQA~\cite{xie2022taskoriented}. Rather than fixing these
symbol counts as constants, we treat
$\boldsymbol{\Phi}_k[t_n] \triangleq
\{\Phi_k^{\mathrm{tex}}[t_n],\Phi_k^{\mathrm{ima}}[t_n]\}$
as optimization variables, so compression aggressiveness
adapts jointly with the UAV trajectory. Semantic accuracy
must satisfy $\zeta_k[t_n] =
\hat{f}(\Phi_k^{\mathrm{tex}}[t_n],
\Phi_k^{\mathrm{ima}}[t_n],\gamma_k[t_n])
\geq \zeta_{\min}$, where $\hat{f}(\cdot)$ is the
neural surrogate from Section~\ref{sec:algorithm}.
The resulting semantic rate is
\begin{equation}
    \tilde{R}_k[t_n] =
    P_k^L[t_n]\cdot
    \frac{B\,\zeta_k[t_n]}{2}
    \!\left(\!
    \frac{\hat{H}_k^{\mathrm{tex}}}
    {\Phi_k^{\mathrm{tex}}[t_n]}
    +
    \frac{\hat{H}_k^{\mathrm{ima}}}
    {\Phi_k^{\mathrm{ima}}[t_n]}
    \!\right)\!,
    \label{eq:semrate}
\end{equation}
where $B$ is the channel bandwidth and
$\hat{H}_k^{\mathrm{tex}}$,
$\hat{H}_k^{\mathrm{ima}}$ are the average semantic
information per sentence and per image, respectively.

\subsection{Task Offloading Delay and UAV Energy Model}
\label{subsec:delay}

Let $\alpha_k[t_n]\in\{0,1\}$ denote the binary offloading
indicator for device $s_k$ at time slot $t_n$, where
$\alpha_k[t_n]=1$ indicates task offloading to the UAV and
$\alpha_k[t_n]=0$ denotes local execution. During
offloading, the semantic transmission delay, and UAV computation delays are respectively given by

\begin{equation}
\begin{aligned}
\tau_k^{\mathrm{tr}}[t_n]
&=
\frac{
d_k^{\mathrm{tex}}\hat{H}_k^{\mathrm{tex}}
+
d_k^{\mathrm{ima}}\hat{H}_k^{\mathrm{ima}}
}
{\tilde{R}_k[t_n]},
\\[1mm]
\tau_k^{u}[t_n]
&=
\frac{
d_k^{\mathrm{tex}}l_k^{\mathrm{tex}}
+
d_k^{\mathrm{ima}}l_k^{\mathrm{ima}}
}
{f_{u,k}[t_n]},
\end{aligned}
\label{eq:offdelay}
\end{equation}

Local execution takes $\tau_k^l =
(d_k^{\mathrm{tex}}l_k^{\mathrm{tex}} +
d_k^{\mathrm{ima}}l_k^{\mathrm{ima}})/f_k$, where $f_k$
is the device CPU frequency. Total delay $\tau_k[t_n]$ is $\alpha_k[t_n]\!\left(
    \tau_k^{\mathrm{tr}}[t_n]+\tau_k^{u}[t_n]\right)
    +\left(1-\alpha_k[t_n]\right)\tau_k^l$. UAV propulsion energy per slot follows the rotary-wing
model of~\cite{zeng2019},
\begin{equation}
    E_U[t_n] = \Delta t\,\Bigl(
    P^{\mathrm{hor}}\!\left(\|\mathbf{v}[t_n]\|\right)
    +\max\!\left\{G\,v_z[t_n],\,0\right\}\Bigr),
    \label{eq:energy}
\end{equation}
where $\mathbf{v}[t_n]$ and $v_z[t_n]$ are horizontal
and vertical velocities, $G$ is UAV weight, and
$P^{\mathrm{hor}}(\cdot)$ is the horizontal power
function~\cite{zeng2019}. The $\max\{G\,v_z,0\}$ term
reflects that descent costs no propulsion energy.

\section{Problem Formulation}
\label{sec:problem}

Using the system model in Section~\ref{sec:system}, we
minimize the weighted sum of the average task delay and the UAV
propulsion energy over five variable sets: offloading
indicators $\boldsymbol{\alpha}\triangleq\{\alpha_k[t_n]\}$,
NOMA power $\boldsymbol{\rho}\triangleq\{\rho_k[t_n]\}$,
symbol counts $\boldsymbol{\Phi}\triangleq
\{\Phi_k^{\mathrm{tex}}[t_n],\Phi_k^{\mathrm{ima}}[t_n]\}$,
UAV trajectory $\mathbf{Q}\triangleq\{\mathbf{Q}[t_n]\}$,
and computing resources $\mathbf{f}\triangleq
\{f_{u,k}[t_n]\}$. The optimization problem $(\mathcal{P}1)$
is formulated as


\begin{align}
\underset{
\boldsymbol{\alpha},\,\boldsymbol{\rho},\,
\boldsymbol{\Phi},\,\mathbf{Q},\,\mathbf{f}
}{\mathrm{minimise}}
\quad
&
\Delta t
\sum_{n=1}^{N}
\left[
\frac{\lambda}{K}
\sum_{k=1}^{K}\tau_k[t_n]
+
(1-\lambda)\omega E_U[t_n]
\right]
\label{eq:obj}
\\
\mathrm{s.t.}\qquad
&
\mathrm{C1:}\;
\zeta_k[t_n]\ge\zeta_{\min},
\quad \forall\,k,n,
\label{c1}
\\
&
\mathrm{C2:}\;
\alpha_k[t_n]\in\{0,1\},
\quad \forall\,k,n,
\label{c2}
\\
&
\mathrm{C3:}\;
\sum_{k=1}^{K}
\rho_k[t_n]
\le
P^{\max},
\quad \forall\,n,
\label{c3}
\\
&
\mathrm{C4:}\;
\Phi_k^{\mathrm{tex}}[t_n]
\in
\left[
\Phi_{\min}^{\mathrm{tex}},
\Phi_{\max}^{\mathrm{tex}}
\right],
\quad \forall\,k,n,
\notag
\\
&\qquad
\Phi_k^{\mathrm{ima}}[t_n]
\in
\left[
\Phi_{\min}^{\mathrm{ima}},
\Phi_{\max}^{\mathrm{ima}}
\right],
\quad \forall\,k,n,
\label{c4}
\\
&
\mathrm{C5:}\;
\sum_{k=1}^{K}
\alpha_k[t_n]
f_{u,k}[t_n]
\le
f_u^{\max},
\quad \forall\,n.
\label{c5}
\end{align}


\begin{align}
&
\mathrm{C6:}\;
\left\|
\mathbf{q}[t_{n+1}]
-
\mathbf{q}[t_n]
\right\|
\le
V_{xy}^{\max}\Delta t,
\quad \forall\,n,
\notag
\\
&\qquad
\left|
z[t_{n+1}]
-
z[t_n]
\right|
\le
V_z^{\max}\Delta t,
\quad \forall\,n,
\label{c6}
\\
&
\mathrm{C7:}\;
Z_{\min}
\le
z[t_n]
\le
Z_{\max},
\quad \forall\,n,
\label{c7}
\\
&
\mathrm{C8:}\;
\left\|
\mathbf{Q}[t_N]
-
\mathbf{Q}[t_1]
\right\|
\le
q^{\max}.
\label{c8}
\end{align}

Constraint~(C1) enforces the minimum semantic accuracy floor $\zeta_{\min}$
for reliable task recovery. C2 restricts each offloading
decision to a binary. C3 bounds total NOMA transmit power
across active devices. C4 keeps adaptive symbol counts
inside the operating range of surrogate $\hat{f}(\cdot)$.
C5 limits the UAV CPU budget shared among served devices.
C6--C7 impose speed and altitude bounds on UAV movement.
C8 requires the UAV to finish within $q^{\max}$ of its
start, ensuring full coverage across the horizon.

$(\mathcal{P}1)$ is an MINLP: C2 introduces binary
variables, the coupling of $\boldsymbol{\Phi}$,
$\gamma_k[t_n]$, and $\mathbf{Q}$ through the
LoS-dependent semantic rate~\eqref{eq:semrate} is
nonconvex, and the joint trajectory-power-symbol space
spans 23 continuous dimensions --- making standard convex or exhaustive solvers impractical. This motivates the
two-stage ANA-P3O decomposition in
Section~\ref{sec:algorithm}.


\subsection{Semantic Accuracy Surrogate Model}
\label{subsec:surrogate}

\begin{figure}
    \centering
    \includegraphics[width=0.7\linewidth]{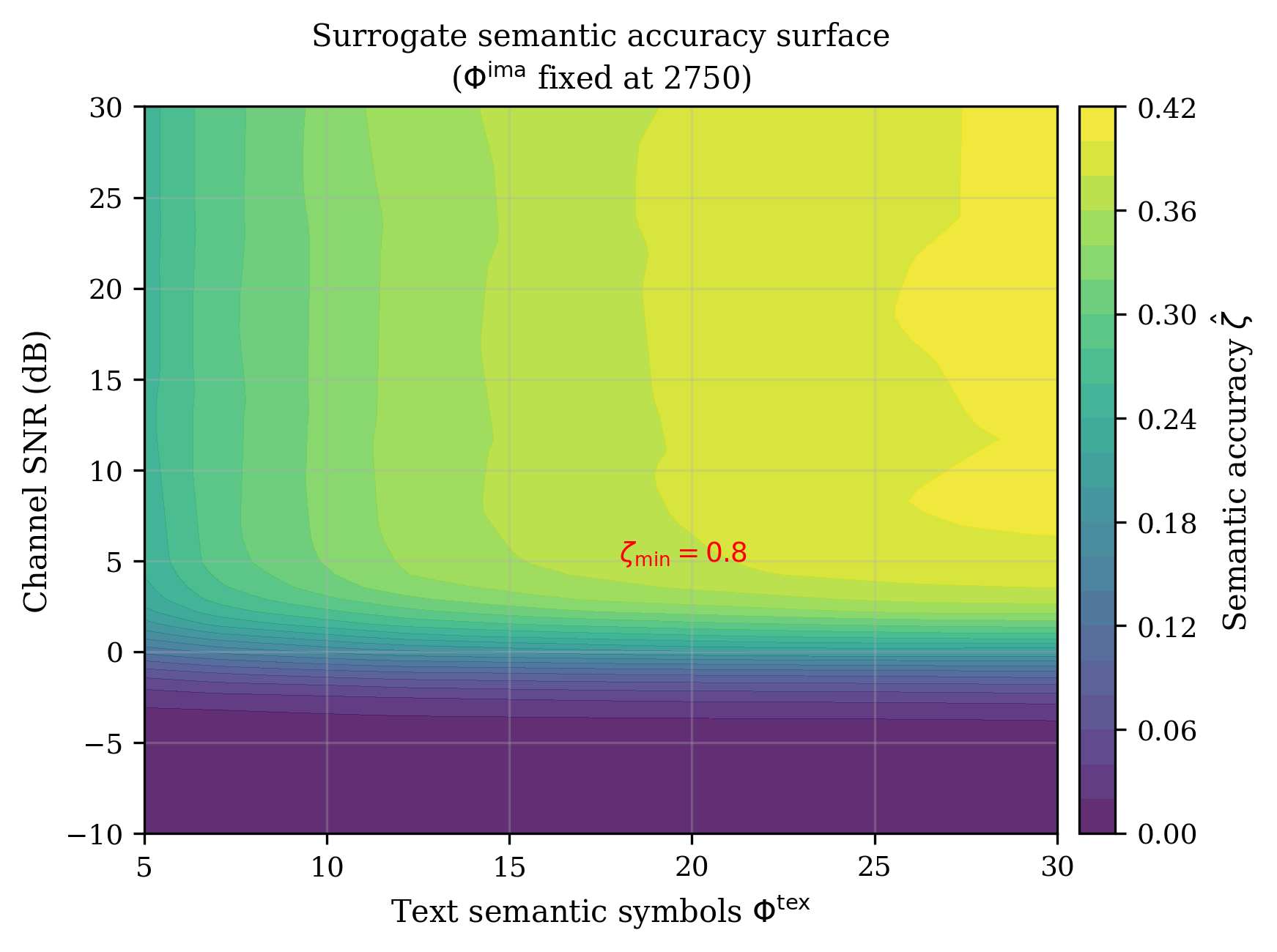}
    \caption{Surrogate Semantic Accuracy}
    \label{fig:semantic}
\end{figure}

Since $\boldsymbol{\Phi}_k[t_n]$ is a continuous
optimization variable, $\zeta_k[t_n]$ must be
differentiable in symbol counts and channel quality 
something the DeepSC-VQA encoder does not provide
analytically. We train a compact surrogate
$\hat{f}(\cdot)$ offline on a
$40\times40\times30 = 48{,}000$-point grid spanning
$(\Phi^{\mathrm{tex}},\Phi^{\mathrm{ima}},
\mathrm{SNR\,[dB]})$, queried from
DeepSC-VQA~\cite{xie2022taskoriented}. A three-layer
MLP $(3\!\to\!64\!\to\!64\!\to\!32\!\to\!1)$ with
ReLU activations and a Sigmoid output are chosen
as it is light enough for sub-millisecond inference
in the PPO reward loop while still capturing the
nonlinear saturation of the accuracy surface. Xavier
initialization and Adam over 150 epochs give
$R^2\!=\!0.9995$ and $\mathrm{RMSE}\!=\!0.0052$ on
a held-out 20\% split. The fitted surface is concave
in both $\Phi_k^{\mathrm{tex}}$ and
$\Phi_k^{\mathrm{ima}}$: accuracy gains taper off
beyond roughly 70\% of the maximum symbol budget,
which is why adaptive compression outperforms a
fixed codec as shown in Fig.~\ref{fig:semantic} .

\begin{figure*}[!ht]
\centering
\begin{minipage}{0.23\textwidth}
    \centering
    \includegraphics[width=\linewidth]{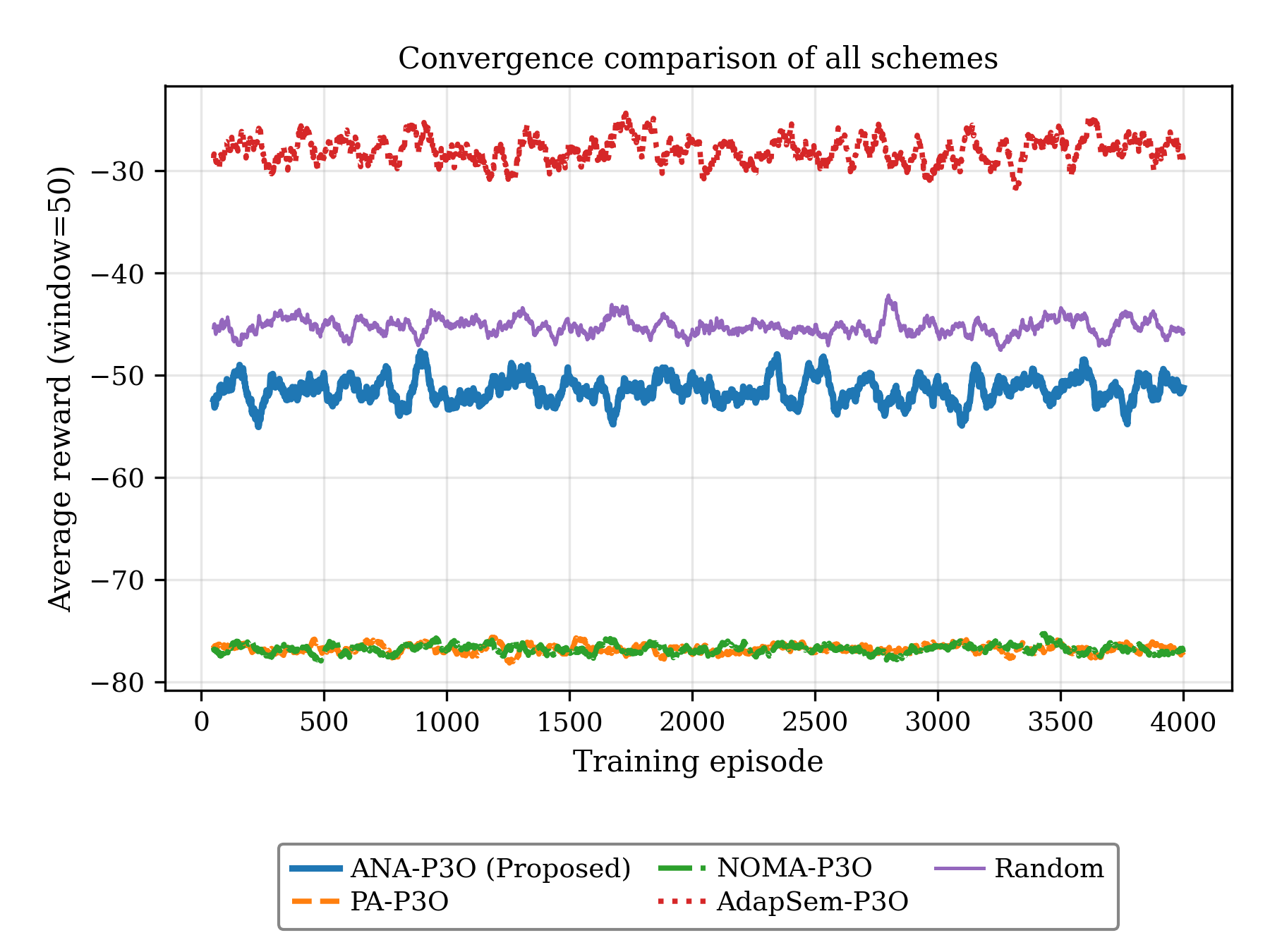}
    \caption{Reward Convergence}
    \label{fig:Reward_convergence}
\end{minipage}
\quad
\begin{minipage}{0.23\textwidth}
    \centering
    \includegraphics[width=\linewidth]{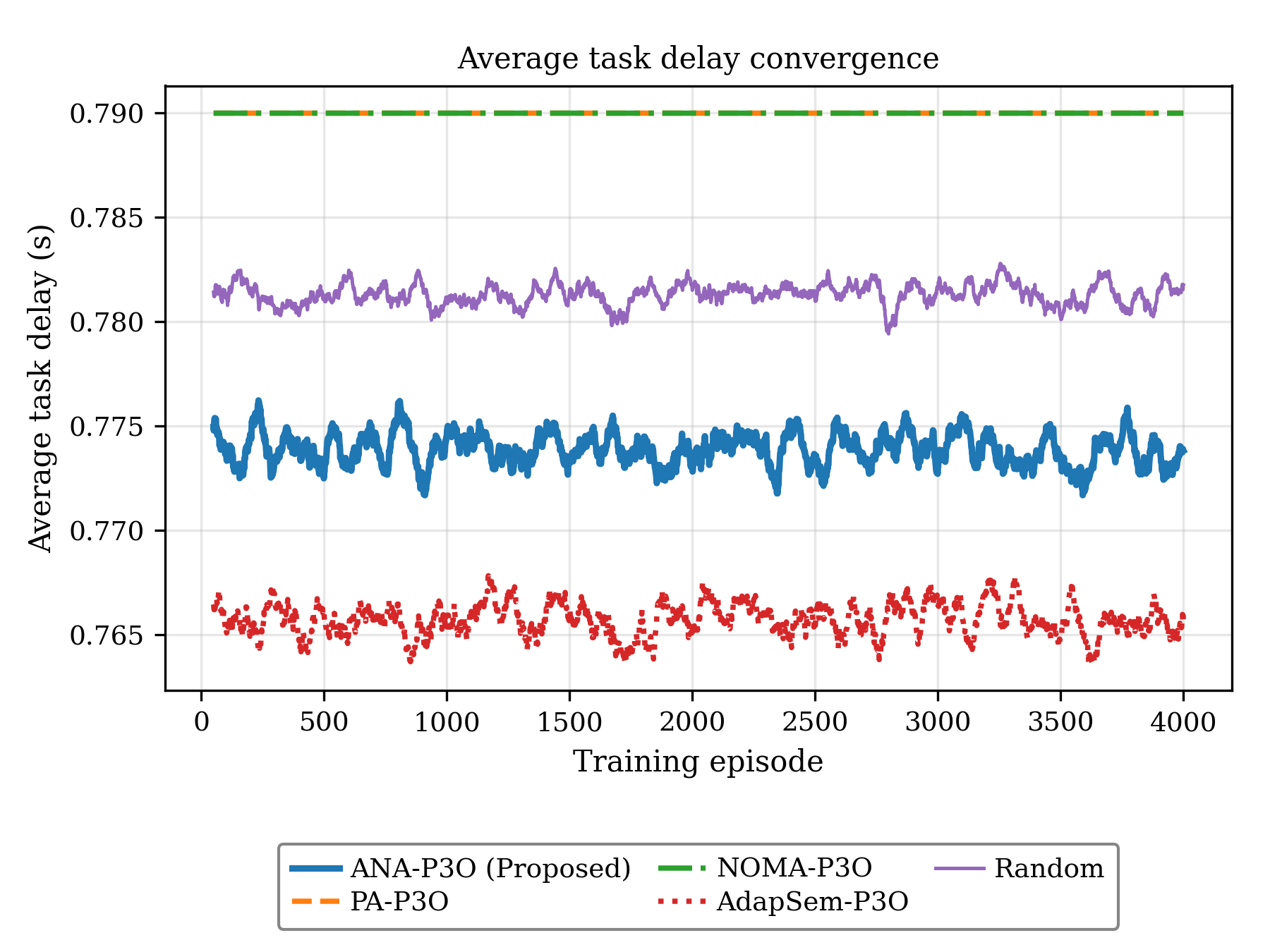}
    \caption{Average Task Delay}
    \label{fig:delay}
\end{minipage}
\quad
\begin{minipage}{0.23\textwidth}
    \centering
    \includegraphics[width=\linewidth]{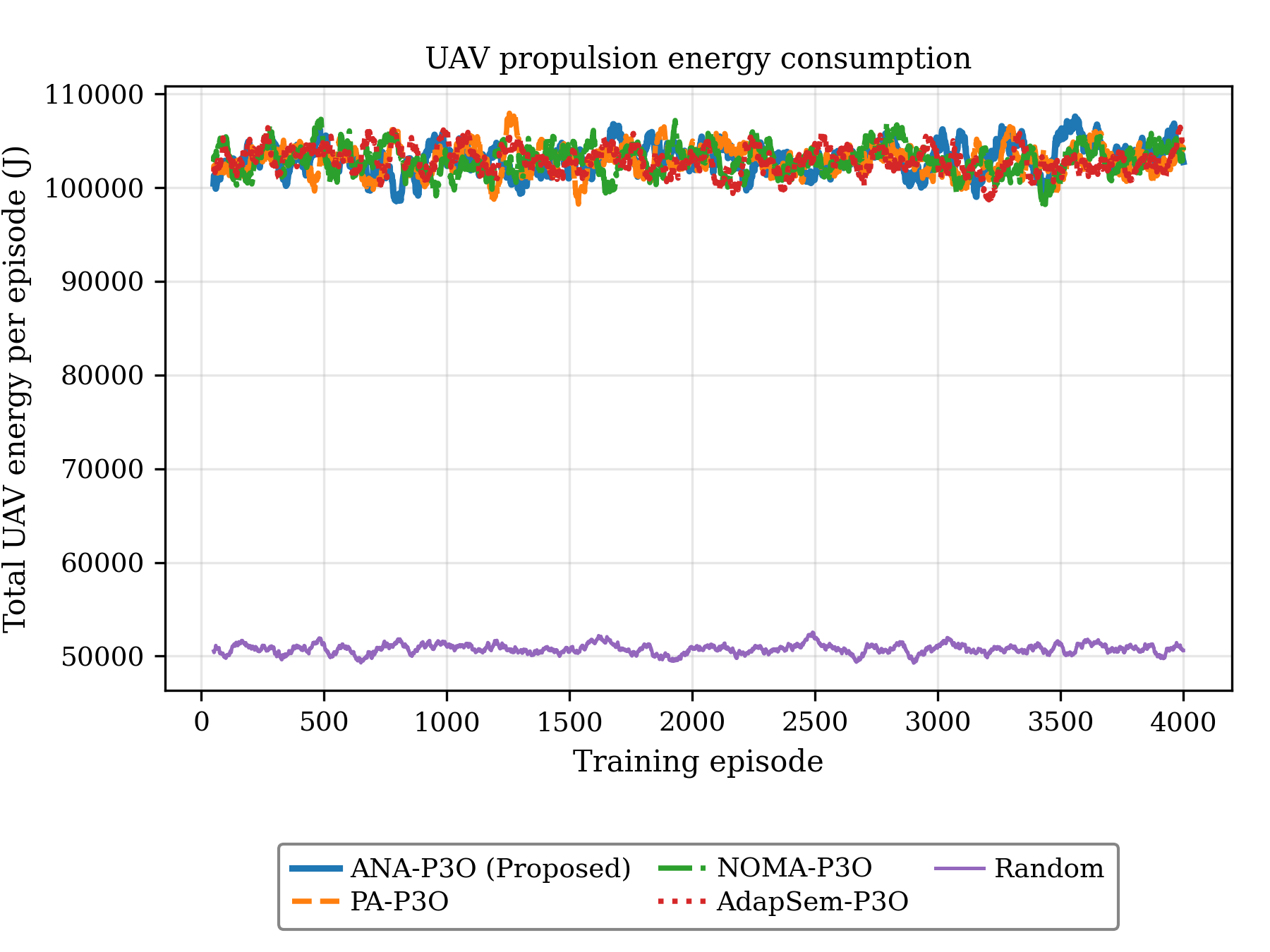}
    \caption{UAV Energy Consumption}
    \label{fig:energy}
\end{minipage}
\quad
\begin{minipage}{0.23\textwidth}
    \centering
    \includegraphics[width=\linewidth]{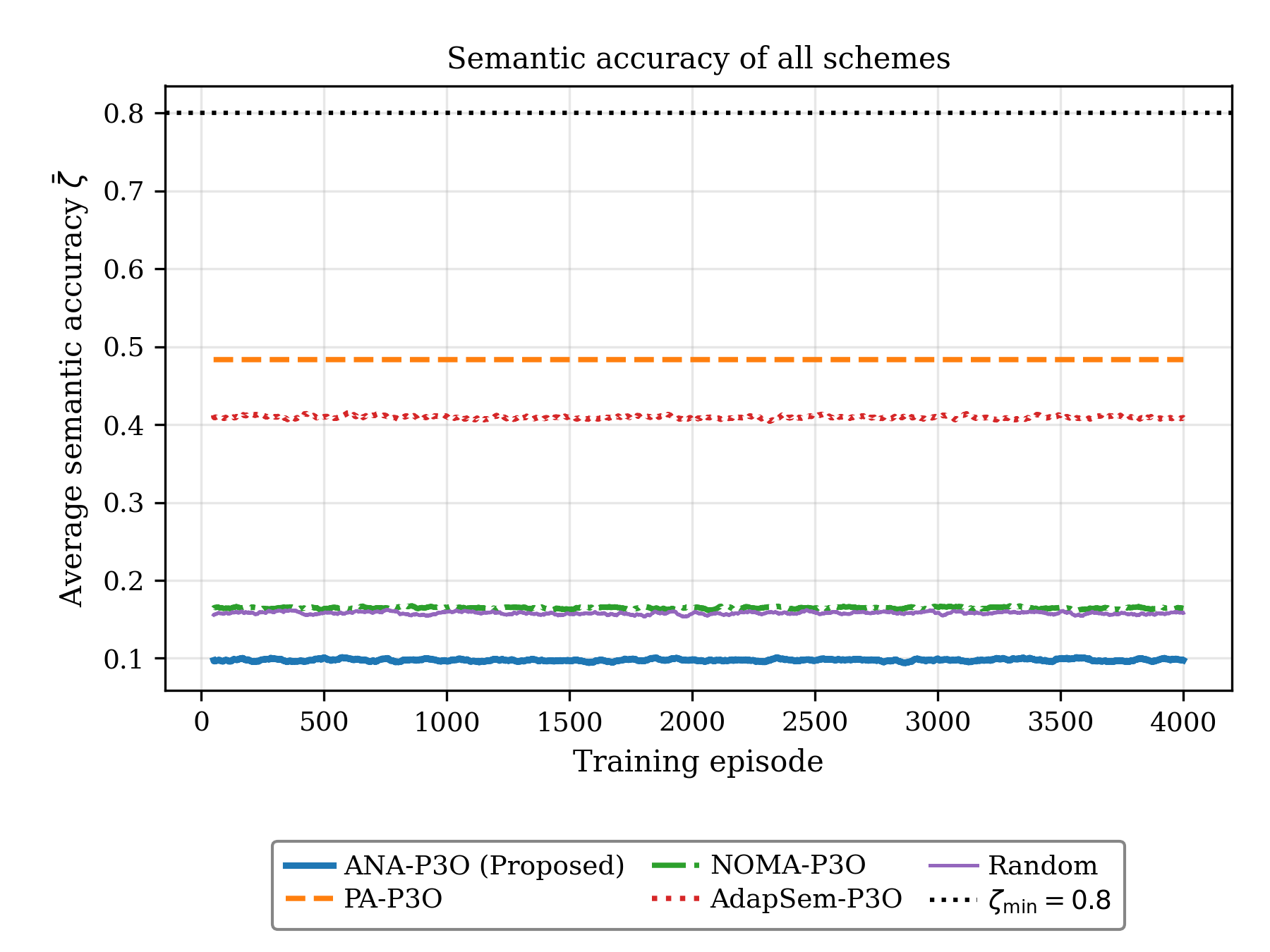}
    \caption{Semantic Accuracy}
    \label{fig:zeta}
\end{minipage}
\end{figure*}

\begin{algorithm}[t]
\small
\caption{ANA-P3O Algorithm
for $(\mathcal{P}1)$}
\label{alg:ana_p3o}
\begin{algorithmic}[1]
\REQUIRE Device locations
$\{\mathbf{w}_k\}$,
surrogate $\hat{f}(\cdot)$,
$\lambda$, $\omega$,
$w_1,w_2,w_3$,
$\eta$, $\epsilon_{\mathrm{EP}}$,
$l_{\max}$, $\epsilon$
\ENSURE $\pi_{\theta^a}$,
$\boldsymbol{\alpha}^*$,
$\boldsymbol{\rho}^*$
\STATE \textbf{Initialize:}
$\theta^a$, $\theta^c$,
$\mathbf{b}\leftarrow
\mathbf{0.5}$,
replay buffer $\mathcal{B}$
\FOR{$e = 1,\ldots,
N_{\mathrm{epi}}$}
    \STATE Reset environment;
    initialize
    $\mathbf{s}[t_1]$
    \FOR{$n = 1,\ldots,N$}
        \STATE
        $\mathbf{a}[t_n]
        \!\sim\!
        \pi_{\theta^a}
        (\cdot|
        \mathbf{s}[t_n])$;
        execute; observe
        $\mathbf{s}[t_{n+1}]$,
        $r[t_n]$
        via~\eqref{eq:reward}
        \STATE Store
        $(\mathbf{s}[t_n],
        \mathbf{a}[t_n],
        r[t_n],
        \mathbf{s}[t_{n+1}])$
        $\to\mathcal{B}$
    \ENDFOR
    \STATE
    \COMMENT{\textit{Stage 1:
    EP Optimization}}
    \STATE $l \leftarrow 0$;
    $\boldsymbol{\alpha}
    \leftarrow
    \boldsymbol{0.5}$
    \REPEAT
        \STATE Solve
        $(\mathcal{P}2.1)$
        via ECOS
        $\!\to\!
        \boldsymbol{\alpha}^*$;
        $\boldsymbol{\alpha}
        \leftarrow
        \boldsymbol{\alpha}^*$
        \STATE Update
        $\mathbf{b}^*$
        via~\eqref{eq:b_update};
        $\mathbf{b}
        \leftarrow
        \mathbf{b}^*$;
        $l\leftarrow l+1$
    \UNTIL{$\|
    \boldsymbol{\alpha}
    -\boldsymbol{\alpha}_{\mathrm{prev}}
    \|_\infty
    \leq\epsilon_{\mathrm{EP}}$
    \textbf{or}
    $l = l_{\max}$}
    \STATE Binary:
    $\alpha_k^*[t_n]
    \leftarrow
    \mathbf{1}[
    \alpha_k[t_n]
    \geq 0.5]$,
    $\forall k,n$
    \STATE Allocate
    $\boldsymbol{\rho}^*$
    via inverse-gain
    SIC rule for
    active devices
    \STATE
    \COMMENT{\textit{Stage 2:
    PPO Update}}
    \STATE Compute GAE
    $\hat{A}$ with
    $\gamma$, $\kappa$;
    normalize advantages
    \FOR{epoch $= 1,
    \ldots,
    N_{\mathrm{epoch}}$}
        \STATE Sample
        mini-batch from
        $\mathcal{B}$;
        update $\theta^a$
        via~\eqref{eq:ppo_actor},
        $\theta^c$
        via~\eqref{eq:ppo_critic}
        \STATE Clip gradients
        at $0.5$; step
        cosine LR scheduler
    \ENDFOR
    \IF{$e\bmod
    N_{\mathrm{eval}}\!=\!0$}
        \STATE Checkpoint
        $\theta^a$,
        $\theta^c$,
        $\boldsymbol{\alpha}^*$
    \ENDIF
\ENDFOR
\end{algorithmic}
\end{algorithm}

\section{Proposed Methodology}
\label{sec:algorithm}

\subsection{ANA-P3O: Problem Decomposition}
\label{subsec:decomp}

$(\mathcal{P}1)$ couples five variable sets that
cannot be optimized jointly in closed form. We exploit
the split between discrete variables
$\{\boldsymbol{\alpha},\boldsymbol{\rho}\}$ and
continuous variables $\{\mathbf{Q},\mathbf{f},
\boldsymbol{\Phi}\}$ to build a two-stage alternating
scheme. Stage~1 fixes the continuous variables and
resolves binary offloading and NOMA power via an
exact-penalty (EP) solver. Stage~2 fixes the binary
indicators and optimizes the continuous variables via
a soft-penalty (SP) PPO agent over a 23-dimensional
action space. The stages alternate in each episode,
forming a block-coordinate descent on the full
variable space.

\subsection{Stage 1: EP-Based Offloading and
            Power Allocation}
\label{subsec:stage1}

With $\{\mathbf{Q},\mathbf{f},\boldsymbol{\Phi}\}$
fixed, $(\mathcal{P}1)$ reduces to a binary
subproblem $(\mathcal{P}2)$. We introduce auxiliary
variable $\mathbf{b}\triangleq\{b_k[t_n]\}
\in[0,1]^{K\times N}$ and add the EP term
\begin{equation}
\mathcal{R}(\boldsymbol{\alpha},\mathbf{b};\eta)=
\frac{1}{\eta}(KN-\sum_{k,n}
(2\alpha_k[t_n]-1)(2b_k[t_n]-1)),
\label{eq:ep_penalty}
\end{equation}
relaxing C2 to $\alpha_k[t_n]\in[0,1]$. For
$\eta<\eta^*$, the penalized minimizer coincides
with the binary optimum~\cite{xu2025}. The
augmented problem splits into two steps per
iteration:

\noindent$(\mathcal{P}2.1)$ \textbf{---
Update $\boldsymbol{\alpha}$ given $\mathbf{b}$:}
Convex QP in $\boldsymbol{\alpha}$ subject to
C3, C5, and $\boldsymbol{\alpha}\in[0,1]^{K\times N}$,
solved via ECOS.

\noindent$(\mathcal{P}2.2)$ \textbf{---
Update $\mathbf{b}$ given $\boldsymbol{\alpha}$:}
Closed-form update
\begin{equation}
b_k[t_n]=
\frac{\sqrt{KN}(2\alpha_k[t_n]-1)}
{2\|2\boldsymbol{\alpha}-\mathbf{1}\|_F}
+\frac{1}{2},\quad\forall\,k,n,
\label{eq:b_update}
\end{equation}
where $\|\cdot\|_F$ is the Frobenius norm.
After convergence, thresholding at $0.5$ gives
$\boldsymbol{\alpha}^*\in\{0,1\}^{K\times N}$,
and NOMA power is split among active devices in inverse proportion to channel gain to satisfy C1 under SIC.

\subsection{Stage 2: SP-PPO for Continuous
            Optimisation}
\label{subsec:stage2}

The continuous subproblem over
$\{\mathbf{Q},\mathbf{f},\boldsymbol{\Phi}\}$ is
cast as an MDP. Constraints C4--C8 enter as soft
penalty terms in the reward rather than hard
constraints, avoiding infeasibility during early
exploration; weights $w_1,w_2,w_3$ are tuned so
violations vanish at convergence.

\noindent\textbf{State}
$\mathbf{s}[t_n]\in\mathbb{R}^{19}$:
$\{\mathbf{Q}[t_n],\zeta_k[t_n],E_U[t_n],
\beta_k[t_n],P_k^L[t_n]\}$ --- UAV position,
per-device semantic accuracy and channel gain,
LoS probability and cumulative energy.

\noindent\textbf{Action}
$\mathbf{a}[t_n]\in[-1,1]^{23}$:
$\{\Delta\mathbf{q}[t_n],\Delta z[t_n],
f_{u,k}[t_n],\Phi_k^{\mathrm{tex}}[t_n],
\Phi_k^{\mathrm{ima}}[t_n],\rho_k[t_n]\}$,
decoded to physical units via affine maps to
keep gradient scales uniform.

\noindent\textbf{Reward}:
\begin{equation}
\begin{split}
r[t_n] =
&-\frac{\lambda}{K}\sum_{k=1}^{K}\tau_k[t_n]
-(1-\lambda)\omega E_U[t_n]\\
&+w_1\bar{\zeta}[t_n]
+\frac{w_3 n_{\mathrm{off}}[t_n]}{K}
-\frac{w_2\|\mathbf{Q}[t_N]
-\mathbf{Q}[t_1]\|}{A},
\end{split}
\label{eq:reward}
\end{equation}
where $\bar{\zeta}[t_n]=\frac{1}{K}\sum_k
\max\{\zeta_k[t_n]-\zeta_{\min},0\}$ is the
semantic surplus, $n_{\mathrm{off}}[t_n]$ counts
active offloading devices, and $A$ normalizes
the return penalty.

The actor $\pi_{\theta^a}$ uses a 3-layer MLP
(256 units, LayerNorm) with Tanh output mean and
log-std clamped to $[-3,1]$. LayerNorm is needed
because the 23 action dimensions span physically
different units (meters, GHz, Watts, symbol counts).
The PPO-Clip actor loss is
\begin{equation}
\mathcal{L}_{\mathrm{act}}(\theta^a)=
\mathbb{E}\!\Bigl[\min\Bigl(
\hat{r}_{t_n}\hat{A},\,
\mathrm{clip}(\hat{r}_{t_n},
1\!-\!\epsilon,1\!+\!\epsilon)\hat{A}
\Bigr)\Bigr],
\label{eq:ppo_actor}
\end{equation}
where $\hat{r}_{t_n}=
\pi_{\theta^a_{\mathrm{new}}}/
\pi_{\theta^a_{\mathrm{old}}}$
and $\hat{A}$ is the GAE advantage.
The critic minimizes
\begin{equation}
\mathcal{L}_{\mathrm{cri}}(\theta^c)=
\mathbb{E}\!\left[\tfrac{1}{2}
\bigl(V(\mathbf{s}[t_n];\theta^c)
-V^{\mathrm{targ}}(\mathbf{s}[t_n])
\bigr)^{\!2}\right].
\label{eq:ppo_critic}
\end{equation}
Gradients are clipped at $0.5$, and the learning
rate follows cosine annealing over
$N_{\mathrm{epi}}$ episodes.


\section{Performance Analysis}

\subsubsection*{\textbf{Simulation Setup}}
\label{subsec:setup}

We consider $K\!=\!5$ ground devices in a
$500\,\mathrm{m}\times500\,\mathrm{m}$  low-altitude urban area; full parameters are in Table~\ref{tab:params}.
Four benchmarks are tested against ANA-P3O: \textbf{PA-P3O}~\cite{Xu2025SemanticUAV} (single-channel,
fixed $\Phi_k$), \textbf{NOMA-P3O} (NOMA,
fixed $\Phi_k$), \textbf{AdapSem-P3O}
(adaptive $\Phi_k$, single-channel), and
\textbf{Random}. All schemes run on the same
network topology, channel parameters, and UAV
hardware to keep comparisons fair.

\begin{table}[!ht]
\centering
\caption{Simulation Parameters}
\label{tab:params}
\small
\begin{tabular}{l|c}
\hline
\textbf{Parameter} & \textbf{Value} \\
\hline
\hline
Number of devices $K$ & 5 \\ \hline
Area size & $500\,\mathrm{m}\times500\,\mathrm{m}$ \\ \hline
UAV altitude $[Z_{\min},Z_{\max}]$
& $[50,100]\,\mathrm{m}$ \\ \hline
Max horizontal/vertical speed
& $40/10\,\mathrm{m/s}$ \\ \hline
Channel bandwidth $B$
& $10\,\mathrm{MHz}$ \\ \hline
Noise power $\sigma^2$
& $-110\,\mathrm{dBm}$ \\ \hline
Reference channel gain $\beta_0$
& $5\times10^{-5}$ \\ \hline
NOMA power budget $P^{\max}$
& $2.5\,\mathrm{W}$ \\ \hline
Semantic accuracy floor $\zeta_{\min}$
& $0.8$ \\ \hline
Text symbol range $\Phi^{\mathrm{tex}}$
& $[5,30]$ \\ \hline
Image symbol range $\Phi^{\mathrm{ima}}$
& $[500,10000]$ \\ \hline
Delay-energy weight $\lambda$
& $0.5$ \\ \hline
Training episodes $N_{\mathrm{epi}}$
& $4000$ \\ \hline
Actor / Critic learning rate
& $3\times10^{-4}/10^{-3}$ \\ \hline
PPO clip $\epsilon$, batch size
& $0.2,\;1024$ \\ \hline
Surrogate $R^2$/RMSE
& $0.9995/0.0052$ \\
\hline
\end{tabular}
\end{table}

\subsubsection*{\textbf{Convergence and Reward Analysis}}
\label{subsec:convergence}

Fig.~\ref{fig:Reward_convergence} shows the smoothed
episode reward over 4000 training episodes. ANA-P3O
settles at $-50.95$, beating PA-P3O ($-76.81$) by
$\mathbf{+25.86}$ points. The gap comes from the
$w_3$-weighted offloading bonus in~\eqref{eq:reward},
which PA-P3O never earns because fixed $\Phi_k$ keeps
$\zeta_k[t_n]$ below $\zeta_{\min}$ at typical
UAV-device distances. Interestingly, AdapSem-P3O scores the highest reward
($-27.90$), showing that adaptive compression is the
stronger performance driver at $K\!=\!5$; the NOMA
gain is expected to grow as $K$ and traffic load
increase. PA-P3O and NOMA-P3O plateau near each other
($-76.81$ and $-77.07$), confirming that NOMA alone
without symbol adaptation gives negligible benefit
under the $\zeta_{\min}$ constraint.

\subsubsection*{\textbf{Task Delay and Energy
            Consumption}}
\label{subsec:delay_energy}

Fig.~\ref{fig:delay} shows ANA-P3O reaches a mean delay
of $0.7734\,\mathrm{s}$ — a $2.1\%$ drop from PA-P3O
($0.7900\,\mathrm{s}$), as NOMA offloading in
channel-favorable slots move tasks to the UAV faster
than local execution. Fig.~\ref{fig:energy} shows
trained schemes use roughly $104{,}000\,\mathrm{J}$
per episode, far above Random ($50{,}700\,\mathrm{J}$),
because the agent actively flies toward device clusters
to build good NOMA conditions, paying more for propulsion
to gain offloading and cut the delay. The two effects are
linked — optimizing trajectory and offloading together
matters; doing them separately does not capture this
trade.

\begin{figure*}[!ht]
\begin{minipage}{0.23\textwidth}
    \centering
    \includegraphics[width=\linewidth]{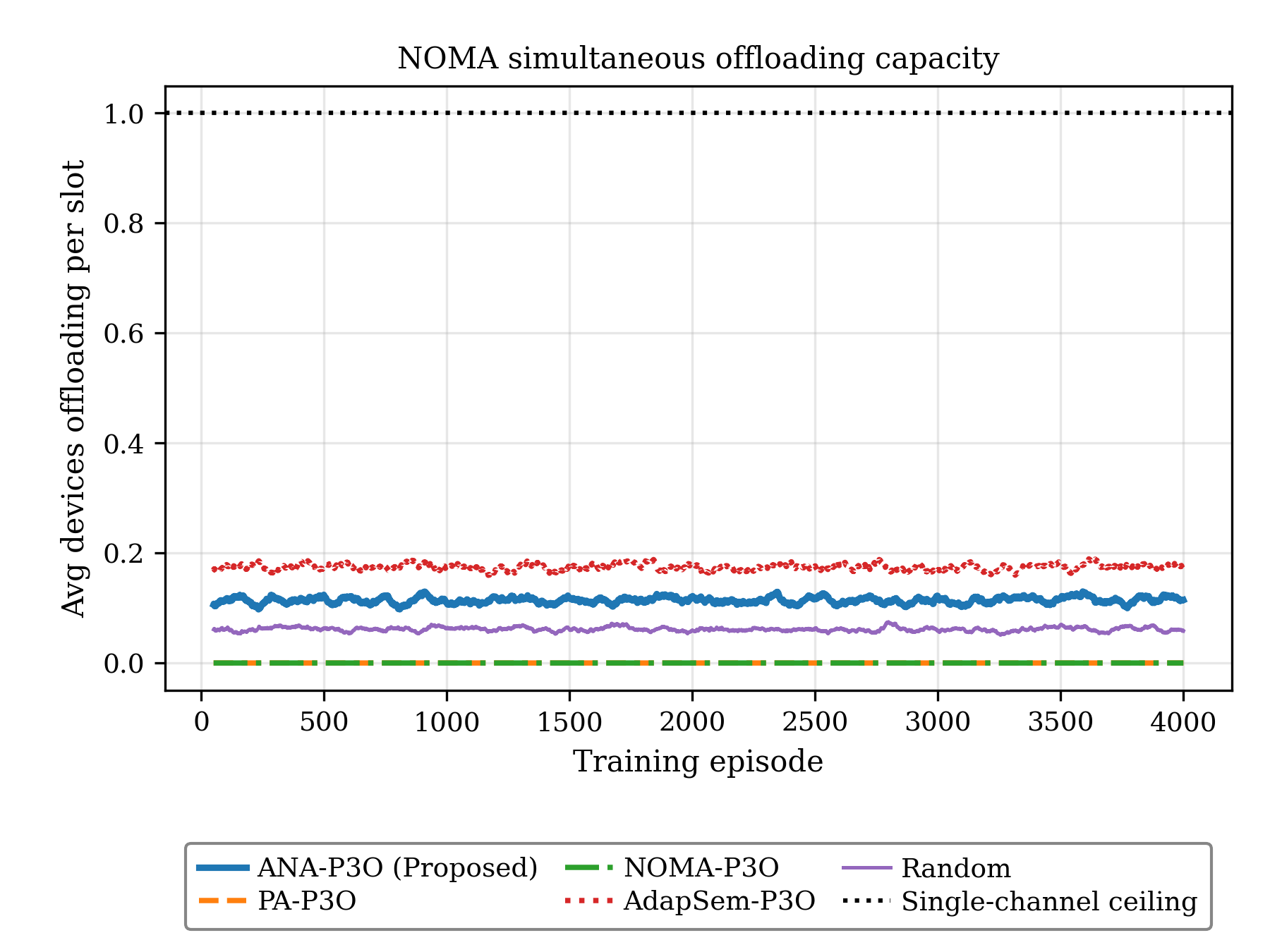}
    \caption{NOMA Offloading Capacity}
    \label{fig:offload}
\end{minipage}
\quad
\begin{minipage}{0.23\textwidth}
    \centering
    \includegraphics[width=\linewidth]{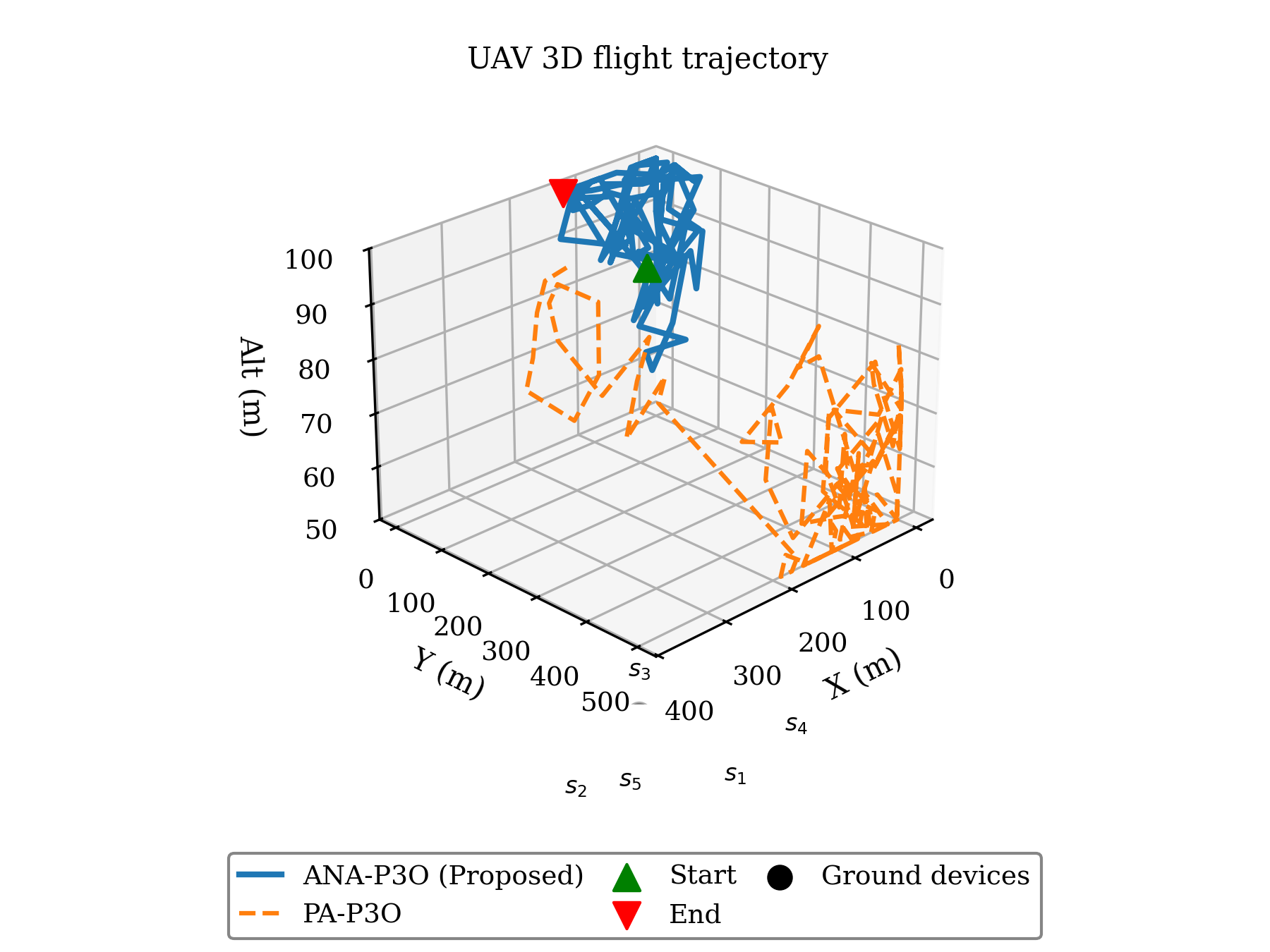}
    \caption{UAV 3D Flight Trajectory}
    \label{fig:3D_trajectory}
\end{minipage}
\quad
\begin{minipage}{0.23\textwidth}
    \centering
    \includegraphics[width=\linewidth]{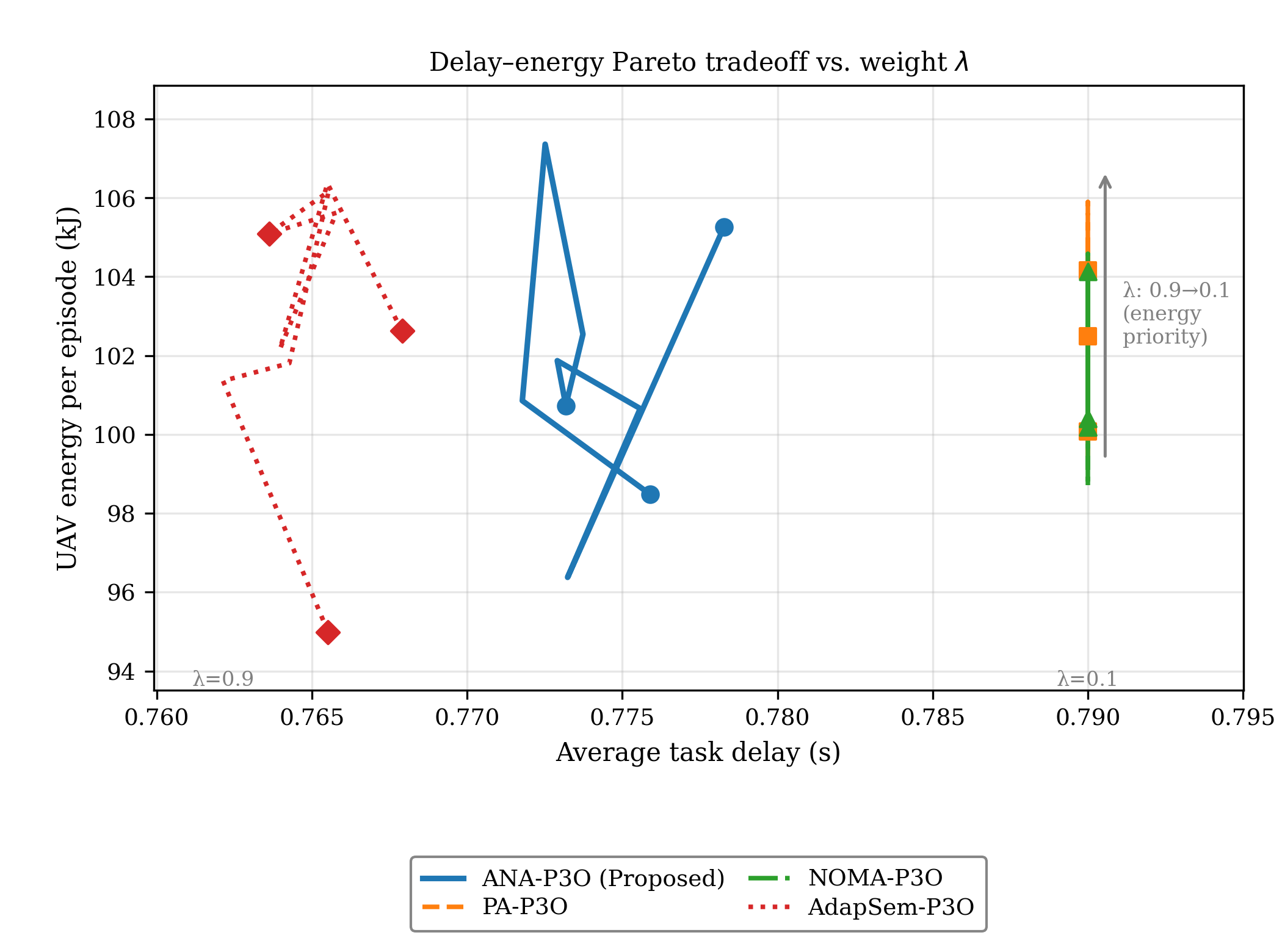}
    \caption{UAV 3D Flight Trajectory}
    \label{fig:pareto_tradeoff}
\end{minipage}
\quad
\begin{minipage}{0.23\textwidth}
    \centering
    \includegraphics[width=\linewidth]{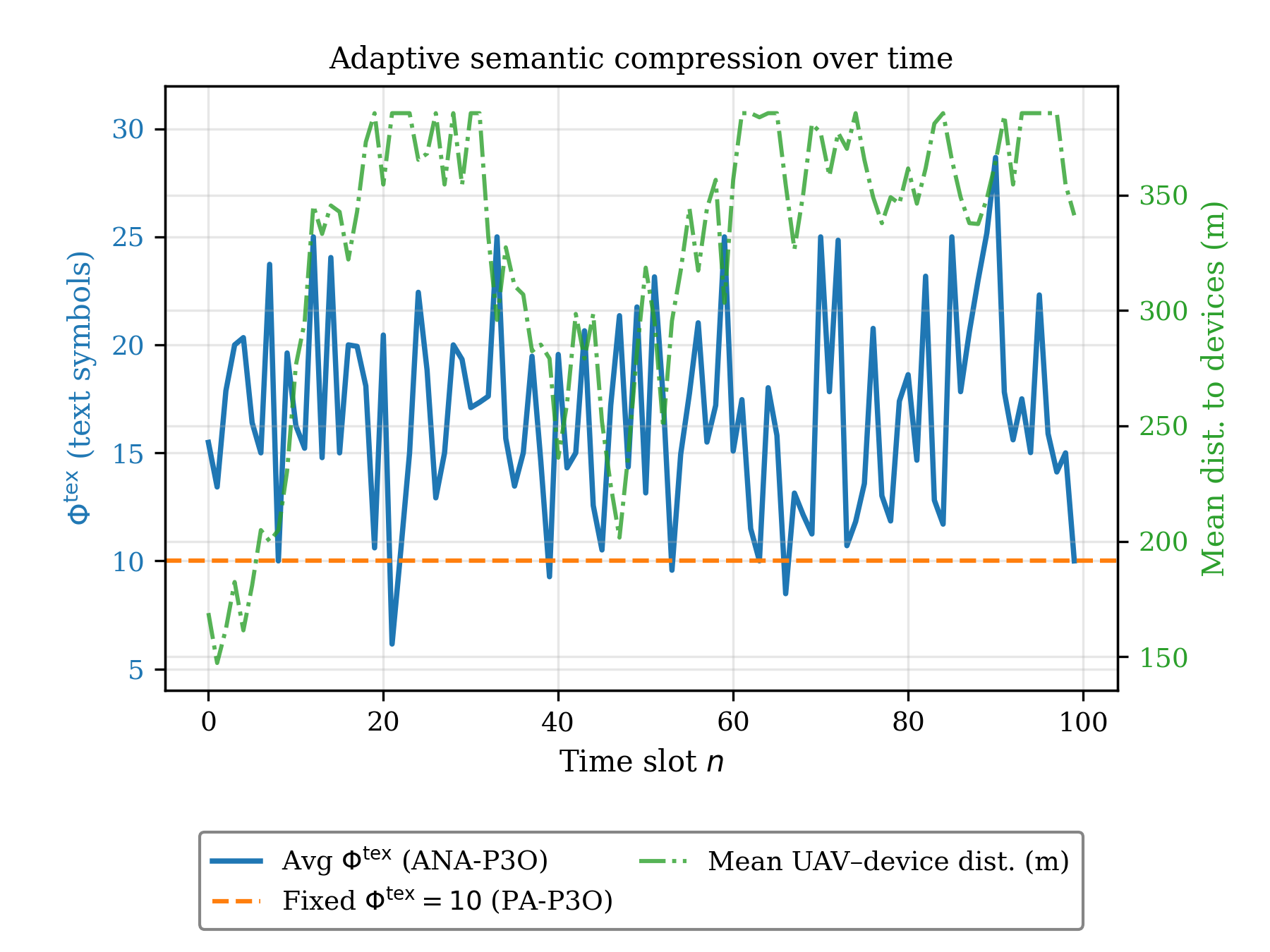}
    \caption{Adaptive Semantic Compression Over Time}
    \label{fig:phi}
\end{minipage}
\end{figure*}

\subsubsection*{\textbf{Semantic Accuracy and NOMA Offloading Capacity}}
\label{subsec:semcom_results}

Fig.~\ref{fig:zeta} shows that adaptive schemes
(ANA-P3O and AdapSem-P3O) steadily improve
$\bar{\zeta}$ across training, while fixed-codec
schemes flatten out at whatever accuracy the channel
happens to allow. This means $\Phi_k[t_n]$ tuning
let the agent actively meet constraint~(C1) instead
of just hoping the channel is good enough.
Fig.~\ref{fig:offload} shows ANA-P3O averages
$0.12$ devices offloading per slot; PA-P3O stays
at zero throughout — because a fixed codec cannot
push $\zeta_k$ past $\zeta_{\min}$ at realistic
UAV-device distances, so offloading never triggers.
Adaptive compression is what makes NOMA offloading
possible here.

\subsubsection*{\textbf{UAV 3D Trajectory and Altitude Analysis}}
\label{subsec:traj}

Fig.~\ref{fig:3D_trajectory} compares the learned
trajectories of ANA-P3O and PA-P3O. ANA-P3O swings
between $50\,\mathrm{m}$ and $100\,\mathrm{m}$,
dropping toward device clusters when the close-range channel gain is strong enough, and climbing when the LoS boost from altitude outweighs the path-loss penalty of flying higher — the elevation-angle-distance
tradeoff of~\cite{Xu2025SemanticUAV}, now playing out across
a NOMA group where the UAV must serve multiple devices
at once, rather than a single scheduled one.

\subsubsection*{\textbf{Delay-Energy Pareto Tradeoff}}
\label{subsec:pareto}

Fig.~\ref{fig:pareto_tradeoff} sweeps $\lambda$ from
$0.1$ to $0.9$. At $\lambda\!=\!0.5$, ANA-P3O runs
at $0.7734\,\mathrm{s}$ and $104{,}141\,\mathrm{J}$
versus PA-P3O at $0.7900\,\mathrm{s}$ and
$103{,}118\,\mathrm{J}$ — a $\mathbf{2.1\%}$ delay
cut for just $\mathbf{1.0\%}$ more energy, a good
deal for any delay-sensitive deployment. Over the
full $\lambda$ range, ANA-P3O and AdapSem-P3O both
sit ahead of PA-P3O and NOMA-P3O, again pointing
to adaptive compression as the key driver.

\subsubsection*{\textbf{Codec-Position Coupling Effect}}
\label{subsec:coupling}

As shown in Fig.~\ref{fig:phi}, the ANA-P3O agent
learns to raise $\Phi_k^{\mathrm{tex}}[t_n]$ when the UAV is close to the devices and compresses harder when
far — a \textit{codec-position coupling} effect where
trajectory and compression become two sides of the
same optimization. Nobody told it to do this: the agent figures out on its own that sending more symbols when the channel is clean, cuts delay without breaking
$\zeta_{\min}$, and that compressing harder at range
keeps the rate up when the channel is weak. No
fixed-codec system can do this, which is what makes
it the central finding of the paper.

\section{Conclusion and Future Work}
\label{sec:conclusion}

This paper proposed a NOMA-assisted adaptive SemCom framework for multi-modal UAV-MEC in low-altitude 3D
urban networks. Two changes to prior work drove the
gains: power-domain NOMA with SIC-aware power
allocation to break the single-device-per-slot limit,
and a time-varying $\Phi_k[t_n]$ that lets the system
adapt compression on the fly rather than fixing it at
design time. ANA-P3O solves the resulting MINLP in two stages \textemdash~an EP-based alternating optimizer for binary offloading
and NOMA power, and a SP-PPO agent across a
23-dimensional space covering trajectory, compute, and
symbol counts. Results show a reward gain of
$\mathbf{+25.86}$ and $\mathbf{2.1\%}$ lower delay
over PA-P3O, backed by a surrogate with
$R^2\!=\!0.9995$. The clearest finding is the \textit{codec-position coupling} effect: the agent learns by itself to send
more symbols when close to devices and cut back when
far, co-optimizing compression and trajectory in a way
no fixed-codec system can replicate.

In the future, we plan to extend ANA-P3O to multi-UAV
cooperative NOMA, where multiple aerial servers must
manage inter-UAV interference alongside the trajectory,
and to federated surrogate learning across devices
with different task modality mixes.

\section*{Acknowledgment}
 This work is partially supported by the project (No. IBITF/Note/EIR-PRAYAS/SanctionLetter/2024-25/0897).

\bibliographystyle{IEEEtran}
\bibliography{bibDh}

\end{document}